\documentclass[aps,prb,twocolumn,superscriptaddress,floatfix,nofootinbib]{revtex4-2}

\usepackage{graphicx}
\usepackage{dcolumn}
\usepackage{bm}
\usepackage{braket}

\usepackage{mystyle}

\begin{document}

\preprint{APS/123-QED}

\title{Interplay of moiré confinement and quantum geometry in paired Wigner crystals}

\author{Yufei Shen}
\affiliation{Department of Physics, University of Wisconsin--Madison, Madison, Wisconsin 53706, USA}
\author{Evan Sheldon}
\affiliation{Department of Physics, University of Wisconsin--Madison, Madison, Wisconsin 53706, USA}
\author{Dmitry Zverevich}
\affiliation{Department of Physics, University of Wisconsin--Madison, Madison, Wisconsin 53706, USA}
\affiliation{Department of Physics, Florida State University, Tallahassee, Florida 32306, USA}
\affiliation{National High Magnetic Field Laboratory, Tallahassee, Florida 32310, USA}
\author{Alex Levchenko}
\author{Ilya Esterlis}
\affiliation{Department of Physics, University of Wisconsin--Madison, Madison, Wisconsin 53706, USA}

\date{\today}

\begin{abstract}
 
We have analyzed how confinement by a honeycomb moiré superlattice affects the energetics of paired Wigner crystals at filling fractions $\nu_m =1/3$ and $1/4$, corresponding to one electron for every 3 and 4 moiré minima, respectively. The problem is mapped to a certain two-electron quantum-dot problem, which we analyze by exact diagonalization and via a variational approach. The influence of quantum geometry of the host electronic band is also investigated. We find that the interplay of strong correlations, moiré confinement, and quantum geometry tends to enhance the stability of chiral paired Wigner crystals, in which the electron pairs in each unit cell carry one unit of orbital angular momentum and form a spin triplet.

\end{abstract}

\maketitle

\section{Introduction}

The Wigner crystal (WC)---the ordered state into which a low-density electron gas freezes when Coulomb repulsion overwhelms kinetic energy \cite{wigner1934}---has long served as a paradigm for strongly correlated electron physics. In a clean two-dimensional electron gas (2DEG), the WC forms at strong coupling, when the dimensionless interaction parameter $r_s\gtrsim30$ \cite{tanatar1989,drummond2009,smith2024}, at the edge of what conventional two-dimensional (2D) systems can reach before disorder effects dominate. Nevertheless, electron solids are now widely observed in crystalline van der Waals materials based on graphene and transition-metal dichalcogenides, owing to the large effective masses and weak dielectric screening in these systems \cite{zhou2026}.  This is alongside a remarkable variety of other correlated and topological phases that includes unconventional superconducting states and integer and fractional Chern insulators \cite{mak2022semiconductor,adak2024,nuckolls2024microscopic}. The phenomenology becomes richer with the introduction of a moiré superlattice, created either by twisting or by lattice mismatch between layers. In the context of WC formation, superimposing a long-period potential on the electron liquid quenches the kinetic energy and singles out the commensurate fillings, enhancing the stability of crystalline states (as well as other correlated insulating phases)  \cite{bikash2021,regan_mott_2020}. It is then natural to ask what other, more exotic states the moiré superlattice can stabilize.

A particularly interesting candidate is a crystal in which \emph{pairs} of electrons occupy each WC unit cell \footnote{ To avoid confusion, we emphasize that our interest here is in paired WC states whose pairing mechanism does not rely on a confining moiré potential. These states are therefore distinct from the recently discovered molecular WCs in moiré systems \cite{li2024}, which rely on the confining potential for molecule formation. Moreover, studies of molecular WCs have focused primarily on $\nu_m > 1$, whereas we consider $\nu_m = 1/c \leq 1$.} , the classical Coulomb cost being compensated by a reduction in zero-point energy~\cite{moulopoulos1992,moulopoulos1993,taut1994}. Although such a paired WC (PWC)  appears unlikely to ever be the true ground state of the homogeneous 2DEG \cite{taut2001,zverevich2026}, the relatively low energy of this state points to a pronounced tendency toward local pairing in the strong-coupling regime. Intriguingly, recent variational quantum Monte Carlo (QMC) calculations based on neural quantum states (NQS) have shown that even a moderate strength commensurate moiré potential can in fact stabilize such a PWC \cite{smith2026}.

A further ingredient, absent from the conventional WC problem, is the quantum geometry of the underlying Bloch bands. Band geometry has been demonstrated to modify the behavior of 2D WCs in striking ways, and its interplay with strong correlations in moiré systems has garnered significant theoretical interest~\cite{zheng2024sublattice,tan2025,desrochers20262,joy2025,kim2026,zeng2025,valenti2025,zverevich2026,karuzin2026,panigrahi2026,zhuang2026,joy2026,tan2024,patri2024,soejima2025,desrochers2026}. Rhombohedral multilayer graphene offers a particularly vivid experimental example, where tuning the substrate alignment drives the system from a putative topological electron crystal~\cite{lu2024,dong2024,soejima2024,zhou2024,dong2024stability,lu2025,walters2025,xie2025} into a host of exotic spin- and valley-polarized superconductors~\cite{zhou2021rtg,han2025,patterson2025,yang2025soc,seo2026,hua2026multi,huo2026spin}. These experiments, together with the observation of quantized anomalous Hall states and superconductivity in the same hBN-aligned devices~\cite{choi2025,kumar2026} and of fractional Chern insulators coexisting with charge density waves in the moir\'e-proximal regime~\cite{aronson2025}, point to the importance of moir\'e superlattices in modifying the competition between electron crystallization and pairing in bands with significant Berry curvature. 

In the present work, we investigate the interplay of crystallization-induced local pairing, moiré superlattices, and band geometry. We argue that, under appropriate conditions, these ingredients work cooperatively to enhance the stability of chiral PWC phases, in which each PWC unit cell is occupied by a spin triplet electron pair carrying one unit of orbital angular momentum.

\section{Model}

The 2DEG Hamiltonian in an external potential is
  \be
    \begin{aligned}
    & H = \sum_{i}\left[\frac{\bfp^{2}_{i}}{2m^{*}} +V_{m}\left(\bfr_i\right)\right]+ \frac 12\sum_{i\neq j} \frac{e^2}{\epsilon|\bfr_i - \bfr_j|},
    \end{aligned}
    \label{eq:H_full}
    \ee
where $m^*$ is the band mass and $\epsilon$ is the dielectric constant of the environment; the neutralizing background is left implicit. The periodic moiré potential $V_m$ experienced by the electrons has the expansion
\be
V_{m}\left(\bfr \right)=\sum_{\bfG}v_{\bfG}\,
   e^{i\bfG\cdot\bfr}.
\label{eq:moire}
\ee
We work throughout with a honeycomb moiré potential, with $\bfG$ labeling the corresponding reciprocal lattice vectors. In the calculations that follow, we retain only the first shell of reciprocal vectors and take a constant amplitude $v_{\bfG}=v > 0$. For a given moiré superlattice, the ground-state properties are characterized by two dimensionless parameters: $r_s = a/a_B^*$, where the effective Bohr radius is $a_B^* = \epsilon\hbar^2/m^*e^2$ and the Wigner-Seitz radius $a$ is related to the density according to $n = 1/\pi a^2$; and $\lambda = v/E_F$, which measures the strength of the moiré potential relative to Fermi energy $E_F = \pi \hbar^2 n/m^*$.

\begin{figure*}
\centering
\includegraphics[width=0.485\textwidth]{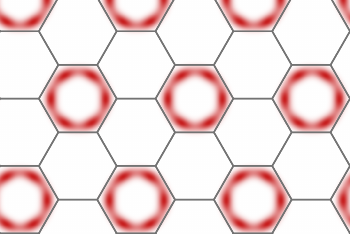}\hfill
\includegraphics[width=0.485\textwidth]{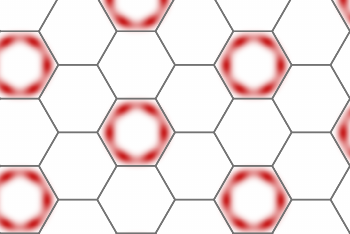}
\caption{Relative-motion probability density $\prod_{n=1}^{N_p}|\varphi(\bfr_{na} - \bfr_{nb})|^2$ of the PWC in a honeycomb moir\'e potential for fillings $\nu_m=1/3$ (left) and $1/4$ (right),
where $\bfr_{na},\bfr_{nb}$ are the positions of the two electrons in pair $n$. Densities are
computed from the ring-Gaussian ansatz Eq.~\eqref{eq:var_wavefunction} at the optimal variational parameters. The sixfold modulation
of the ring reflects the anisotropy $\Delta$ induced by the moir\'e potential. }
\label{fig:paired_crystal}
\end{figure*}

In the absence of a moiré potential, the ground state of the 2DEG at large $r_{s}$ is the ordinary WC with one electron per unit cell. A moiré potential  commensurate with the ordinary WC stabilizes a ``generalized WC'' state~\cite{wang_correlated_2020,regan_mott_2020,li2021continuous,shabani_deep_2021,nieken_direct_2022}. Here we consider the regime in which the moiré superlattice is \textit{incommensurate} with the triangular monatomic WC, but is commensurate with a triangular WC of electron \textit{pairs}. We therefore set aside the fate of the ordinary crystal---whether it is merely distorted or destabilized altogether---and focus on the PWC. We write the moiré filling fraction as $\nu_m = 1/c$, corresponding to one electron per $c$ moiré minima.   Commensurability of the honeycomb moiré potential with the triangular PWC then fixes the magnitude of the first reciprocal lattice vector to a discrete set of allowed values
\be
G=\frac{4\pi\sqrt{c}}{\sqrt{3}}\frac{1}{a_{\text{PWC}}},
 \qquad c=1,3,4,7,9,12,\dots,
\label{eq:G}
\ee
where $a_{\text{PWC}}=\sqrt{4\pi/\sqrt{3}}\,a$ is the PWC lattice constant. The allowed values of $c$ are the ``Löschian numbers'' $i^{2}+ij+j^{2}$, with $i,j$ nonnegative integers. 
A sketch of the PWC locked to a honeycomb moiré potential is shown in Fig.~\ref{fig:paired_crystal} for $\nu_m=1/3$ and $1/4$. 

\section{Variational analysis of the moiré PWC}

\subsection{Variational many-body wave function}

We analyze moiré PWC states using the variational $N$-electron wave function
    \be
    \Psi(\bfr_1, \bfr_2, \ldots, \bfr_N) = \prod_{n=1}^{N_p} \psi\left(\frac{\bfr_{na}+\bfr_{nb}}{2} -\bfR_n, \bfr_{na} - \bfr_{nb}\right),
    \label{eq:hartree_wf}
    \ee
where $\bfr_{na}$ and $\bfr_{nb}$ are the coordinates of two paired electrons localized near the PWC lattice site $\bfR_n$, $\psi$ is the pair wave function, and $N_p=N/2$ is the number of pairs. 

The wave function Eq.~\eqref{eq:hartree_wf} is designed to include exchange effects within a pair (the spatial pair wave function should be fully antisymmetrized together with the spin part of the wave function), but neglects exchange between pairs, which is exponentially small in the strongly interacting large-$r_s$ limit. 
In this limit, the electrons on distant sites see one another only through their mean charge and the paired crystal is a triangular lattice of composite charge-$2e$ objects carrying an additional internal energy. The energy per electron accordingly splits into classical lattice (Madelung) and intra-pair contributions:
\be
\frac{E_{\text{PWC}}}{N}=\frac{\beta}{2}\frac{\left(2e\right)^{2}}{\epsilon a_{\text{PWC}}}
 +\frac{E_{0}}{2},
\label{eq:paired_crystal_energy}
\ee
where $\beta\approx-2.107$ is the Madelung constant of the triangular lattice; the factor $(2e)^2$ reflects the doubled charge in each PWC unit cell and the factors of $1/2$ arise because there are half as many pairs as electrons.   The pair energy $E_0$ is the lowest eigenvalue of the two-electron Hamiltonian
\be
\begin{aligned}
 H_{\text{pair}}&=\frac{P^{2}}{2M}+\frac{M\omega_{0}^{2}}{2}R^{2}
   +\frac{p^{2}}{2\mu}+\frac{e^{2}}{\epsilon r}+\frac{\mu\omega_{0}^{2}}{2}r^{2} \\
 &  \qquad +V_{m}\!\left(\bfR+\frac{\bfr}{2}\right)
   +V_{m}\!\left(\bfR-\frac{\bfr}{2}\right),
\end{aligned}
\label{eq:H}
\ee
where $\bfr=\bfr_{a}-\bfr_{b}$ and $\bfR=\left(\bfr_{a}+\bfr_{b}\right)/2$ are the relative and center-of-mass coordinates of the pair, respectively, and $M=2m^{*}$ and $\mu=m^{*}/2$ are the total and reduced masses. The pair Hamiltonian describes two electrons at positions $\bfr_{a,b}$ in a harmonic trap of frequency $\omega_{0}$ generated self-consistently by the surrounding triangular lattice of pairs, repelling one another through the Coulomb interaction and subject to the moiré single-particle potential. The stiffness of the harmonic trap is $\mu\omega_{0}^{2}=\gamma e^{2}/2\epsilon a_{\text{PWC}}^{3}$, with the
dimensionless coefficient $\gamma$ given by the dipolar lattice sum $
\gamma=\sum_{\left(i,j\right)\neq0}\left(i^{2}+ij+j^{2}\right)^{-3/2}\approx 11.03$.
We note that the moiré term couples the two coordinates, so the wave function no longer factorizes into relative and center-of-mass parts. As we show below, however, a factorized ansatz, which accurately describes the pair energy in the absence of the moiré potential, still captures the essential physics. Reducing the many-body crystal problem to the two-body problem of Eq.~\eqref{eq:H}, which isolates the physics of a single pair in the form of an effective two-electron quantum dot, is the central simplification of our approach.

\subsection{Variational pair wave function}

Before reporting the results of exact diagonalization of Eq.~\eqref{eq:H}, we describe a variational ansatz that makes the underlying physics transparent.  We consider a variational two-electron wave function of the factorized form $\psi(\bfR, \bfr) = \Phi(\bfR)\varphi(\bfr)$ with
\be
\begin{aligned}
\Phi\left(\bfR\right)&=\frac{1}{\sqrt{2\pi\sigma^{2}}} \exp\left(-\dfrac{R^{2}}{4\sigma^{2}}\right),\\
\varphi\left(\bfr\right)&=\frac{1+\Delta\cos 6\theta}{\sqrt{2\pi\left(1+\Delta^{2}/2\right)}}
\mathcal N \exp\left[-\frac{\left(r-r_{0}\right)^{2}}{4\xi^{2}}\right],
\end{aligned}
\label{eq:var_wavefunction}
\ee
where the normalization $\mathcal N$ is approximately given by $1/\sqrt{\sqrt{2\pi}r_{0}\xi}$ for $\xi \ll r_0$.
From comparisons with exact diagonalization, we observe that the center-of-mass motion is well captured variationally by an isotropic Gaussian wave packet of width $\sigma$ localized at the PWC lattice site. Coulomb repulsion pushes the electrons
apart, so the relative wave function is better approximated as being peaked on a \emph{ring} of radius
$r_{0}$ with radial width $\xi$. 
Finally, a honeycomb moiré potential breaks the continuous rotational symmetry of
the isolated pair down to $C_{6}$, so we endow the ring with a sixfold density
modulation of amplitude $\Delta$.

The intra-pair variational energy $E_{0}$ is calculated by averaging Eq.~\eqref{eq:H} over the trial state Eq.~\eqref{eq:var_wavefunction}, which gives
\begin{widetext}
\be
\begin{aligned}
    E_{0}&\approx M\sigma^{2}\omega_{0}^{2}+\frac{\hbar^{2}}{4M\sigma^{2}}
     + \frac{\hbar^{2}}{8\mu\xi^{2}}
     +\frac{3\mu\omega_{0}^{2}}{2}\xi^{2}
     +\frac{e^{2}}{\epsilon r_{0}}+\frac{\mu\omega_{0}^{2}}{2}r_{0}^{2}
     +\frac{9\hbar^{2}}{\mu r_{0}^{2}}\frac{\Delta^{2}}{1+\Delta^{2}/2}
      \left(1+\frac{\xi^{2}}{r_{0}^{2}}\right)\\
    &\qquad +12v\,e^{-\frac{G^{2}\sigma^{2}}{2}}\left[
      J_{0}^{\text{c}}\!\left(\frac{Gr_{0}}{2}\right)
     -\frac{2\Delta}{1+\Delta^{2}/2}J_{6}^{\text{c}}\!\left(\frac{Gr_{0}}{2}\right)
     +\frac{\Delta^{2}/2}{1+\Delta^{2}/2}J_{12}^{\text{c}}\!\left(\frac{Gr_{0}}{2}\right)
      \right],
    \end{aligned}
    \label{eq:varE}
\ee
where 
    \be
    \begin{aligned}
    J_{m}^{\text{c}}\left(z\right) &\equiv J_{m}\left(z\right) -\frac{G^{2}\xi^{2}}{8}\left[\frac{J_{m+1}\left(z\right)-J_{m-1}\left(z\right)}{2z}
     +\left(1-\frac{m^{2}}{z^{2}}\right)J_{m}\left(z\right)\right].
     \end{aligned}
    \ee
    \end{widetext}

    \begin{figure*}[t!]
\centering
\includegraphics[width=\textwidth]{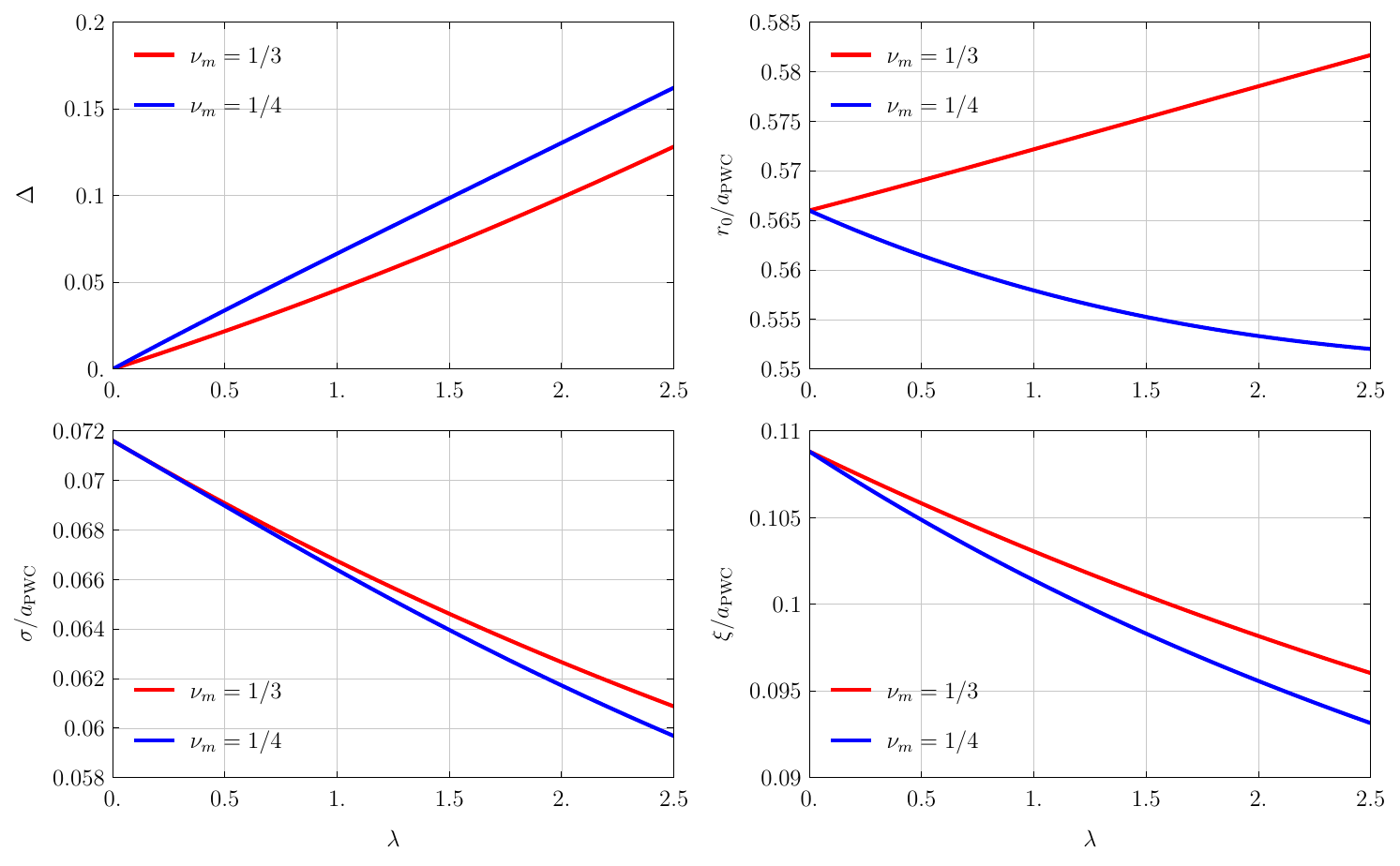}
 \caption{Optimized variational parameters $\Delta$, $r_{0}$, $\sigma$ and $\xi$ as functions of
the moiré depth $\lambda$ at $r_{s}=80$, for filling $\nu_m=1/3$ and $1/4$.
For both fillings the moiré cell is comparable to the pair size $r_0^\star$, and the corresponding curves track one another closely.}
 \label{fig:params}
\end{figure*}

To obtain Eq.~\eqref{eq:varE}, we have made use of the fact that, within the ansatz Eq.~\eqref{eq:var_wavefunction}, the average of a function $g(r)$ to leading order in $\xi/r_0$ is 
\be
\left\langle g\left(r\right)\right\rangle_{\varphi} \approx g\left(r_{0}\right)+\xi^{2}\left(\frac{g^{\prime\prime}\left(r_{0}\right)}{2}+\frac{g^{\prime}\left(r_{0}\right)}{r_{0}}\right).
\label{eq:average_law}
\ee
The first line of Eq.~\eqref{eq:varE} is the internal energy of the pair in the absence of the moiré potential. This includes the zero-point and confinement costs for the relative and center-of-mass motion, the balance of Coulomb repulsion against the trap that sets the pair size, and the kinetic energy penalty for the sixfold modulation. The second line is the moiré coupling, projected onto the $m=0,6,12$ angular harmonics sourced by the $C_{6}$ charge density. The Gaussian prefactor $\exp(-G^{2}\sigma^{2}/2)$ is a Debye--Waller factor from center-of-mass fluctuations, while the functions $J_{m}^{\text{c}}$ contain the leading effect of the finite radial width $\xi$ of the ring. Equation Eq.~\eqref{eq:varE} must be minimized over all four parameters $(\sigma,r_{0},\xi,\Delta)$. As we will demonstrate below, these provide sufficient variational freedom to qualitatively understand the results of the exact diagonalization.\footnote{Since a ground state cannot have nodes,  the modulation is restricted to $|\Delta|<1$.}

Before turning to the full problem, it is instructive to consider the case $v=0$, which provides the reference against which the effects of the moiré potential are measured \cite{zverevich2026}. In this limit, $\Delta_\star = 0$ and the ring is isotropic. The remaining terms decouple, and minimizing each separately gives
\be
  \xi_{\star}^{2}=\frac{\hbar}{2\sqrt{3}\,\mu\omega_{0}},
  \quad
  \sigma_{\star}^{2}=\frac{\hbar}{2M\omega_{0}},
  \quad
  r_{0}^{\star}=\left(\frac{e^{2}}{\epsilon \mu\omega_{0}^{2}}\right)^{1/3}.
  \label{eq:opt-params-no-moire}
\ee
The pair energy is then
\be
  E_{0}^{\min}\big|_{v=0}=\frac{3}{2}\,\frac{e^{2}}{\epsilon r_{0}^{\star}}
  +\left(1+\frac{\sqrt{3}}{2}\right)\hbar\omega_{0}.
  \label{eq:E0-min}
\ee
The first term is the classical electrostatic energy of the pair, set by the  balance between intra-pair repulsion and harmonic confinement in the ``cage'' generated by the crystal. The second is the combined zero-point energy of the one-dimensional radial and two-dimensional center-of-mass motions. The ratio of the quantum term to the classical term scales as $1/\sqrt{r_s}$. For $v\neq 0$ the moiré terms couple all four variational parameters, which acquire a nontrivial dependence on $v$. 

Below we focus on the filling fractions $\nu_m=1/3$ and $1/4$, for which the honeycomb moiré cell size is comparable to the intrinsic pair size and the ring-shaped pair remains centered on a moiré maximum. Specifically, the natural pair size $r_0^\star\simeq 0.566\,a_{\text{PWC}}$ should be compared with the diameter of the moiré hexagon, i.e., the distance between its opposite minima, $2a_{\text{PWC}}/\sqrt{3c}$, which approximately equals $0.667\,a_{\text{PWC}}$ at $\nu_m=1/3$ and $0.577\,a_{\text{PWC}}$ at $\nu_m=1/4$, so that $r_0^\star$ amounts to $85\%$ and $98\%$ of the hexagon diameter, respectively. For smaller fillings, $\nu_m<1/4$, the corrections to $E_0$ from the moiré potential are exponentially suppressed, as can be seen from the prefactor in the second line of Eq.~\eqref{eq:varE}. At $\nu_m=1$, in contrast, the paired crystal is unstable already for a relatively weak moiré potential because the natural pair size almost exactly matches the distance between neighboring moiré minima (the distance between neighboring minima is $a_{\text{PWC}}/\sqrt{3}\simeq 0.577\,a_{\text{PWC}}$, while $r_0^\star\simeq 0.566\,a_{\text{PWC}}$). The energy is lowered by moving the center of the pair to the midpoint of a bond connecting two minima and locking its orientation along the bond. We do not consider this resulting dimerized state.

\begin{figure}[t!]
\centering
\includegraphics[width=\linewidth]{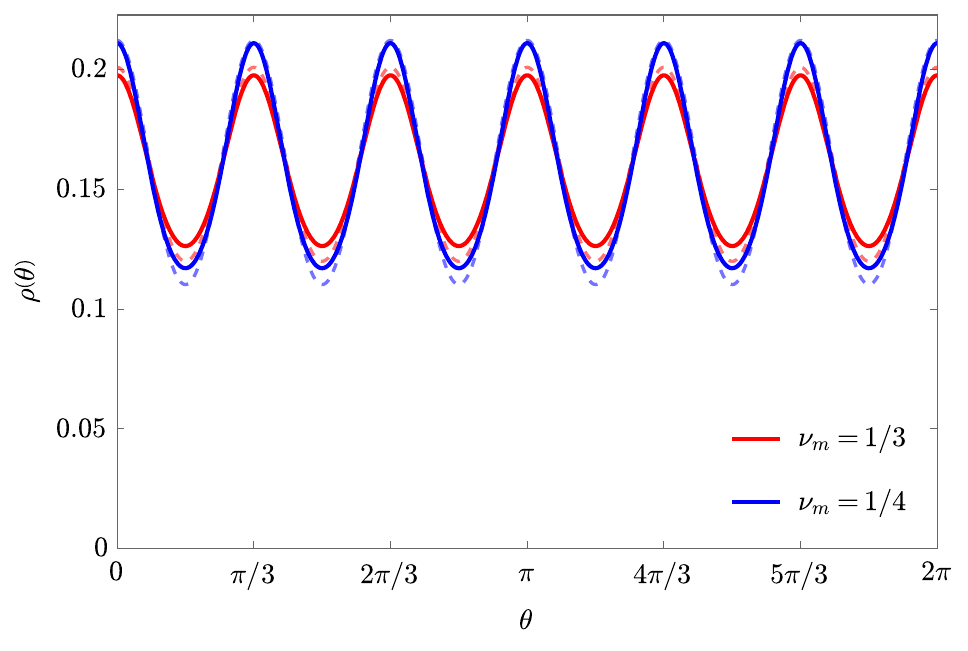}
 \caption{Normalized angular probability density of the relative motion as a function of
the angle $\theta$ for $\lambda=2.5$ and $r_s=80$, for $\nu_m=1/3,1/4$. Solid lines show
results from exact diagonalization of Eq.~\eqref{eq:H}. Dashed lines show the variational
result $\rho(\theta)$, with
$\Delta$ obtained from the numerical minimization of the variational energy. The amplitude of
the sixfold modulation is set by $\Delta$. }
 \label{fig:angular}
\end{figure}

\subsection{Results for $\nu_{m}=1/3$ and $1/4$}
\label{sec:results}

\begin{figure}
\centering
\includegraphics[width=\linewidth]{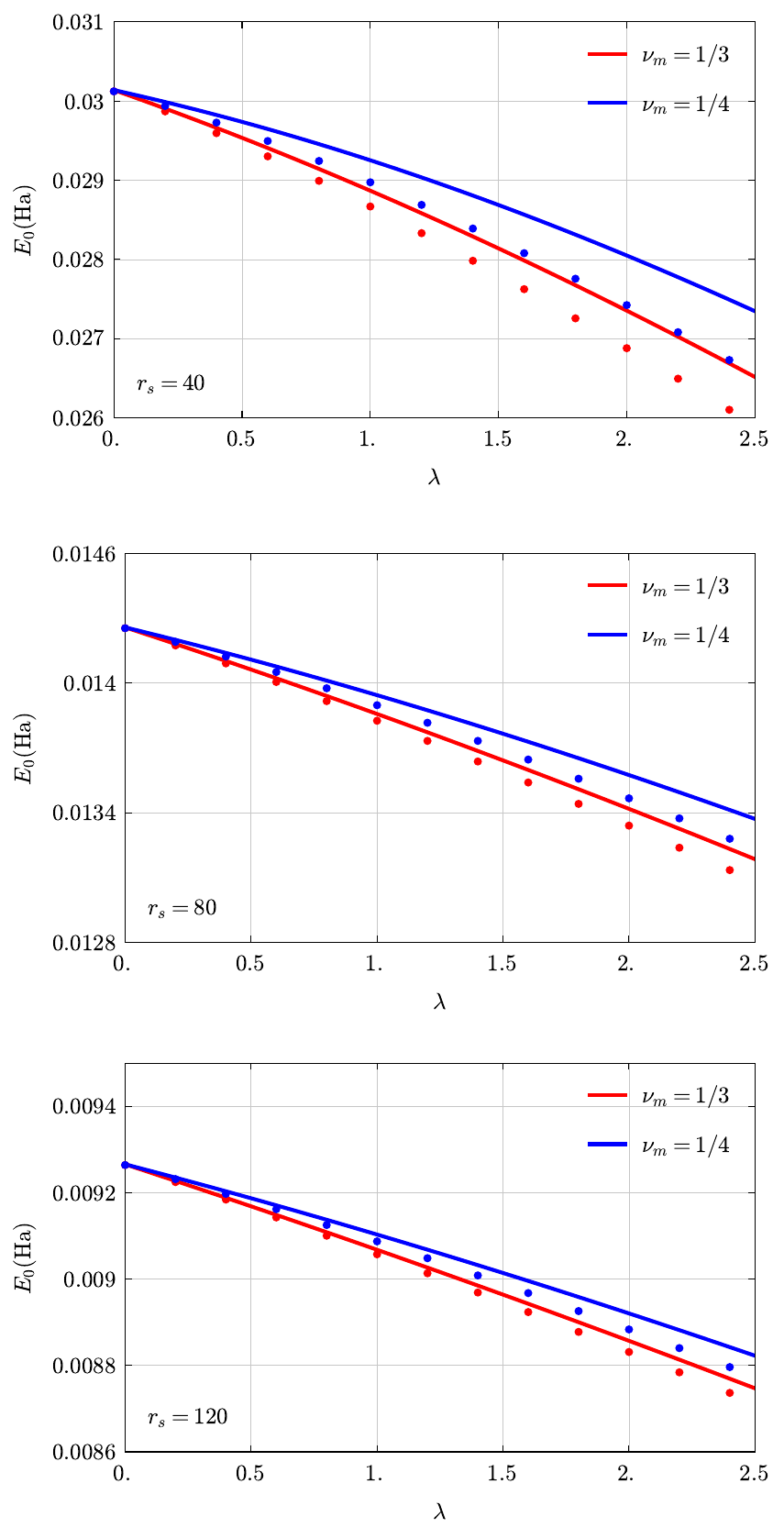}
 \caption{Pair energy $E_{0}$ in Hartree units ($e^2/\epsilon a_B^*$) as a function of moiré strength $\lambda$ at representative values of $r_{s}$ for $\nu_m=1/3$ and $1/4$. Discrete data points are obtained from exact diagonalization of Eq.~\eqref{eq:H}, while the continuous curves are obtained by optimizing Eq.~\eqref{eq:varE}. Both $\nu_m=1/3$ and $1/4$ energies decrease monotonically.  Filling $\nu_m=1/4$ remains less favorable than the $\nu_m=1/3$ state over the whole range of moiré strengths considered.}
 \label{fig:energies}
\end{figure}

The pair energies $E_0$ for the moiré PWC are reported in Fig.~\ref{fig:energies} as a function of $\lambda$  for $r_s = 40$, $80$, and $120$, for both $\nu_m = 1/3$ and 1/4. We compare the pair energy obtained by exact diagonalization of Eq.~\eqref{eq:H} with the approximate energy Eq.~\eqref{eq:varE} based on the simplified pair wave function.

As they must, the $\lambda=0$ values coincide for both filling fractions. Since the moiré cell is comparable to the unperturbed pair size $r_{0}^{\star}$ for $\nu_m=1/3$ and $1/4$, the energy is lowered  already at small $\lambda$, with filling $\nu_m=1/3$ having the lower energy. 
From the figure it can also be seen that the variational pair energy Eq.~\eqref{eq:varE} qualitatively captures the trends in the exact diagonalization, and is most accurate at larger $r_s$ and smaller $\lambda$, which is also where its form is best justified.
Further insight into the pair energetics can be gained by analyzing the optimized parameters, which are shown in Fig.~\ref{fig:params}.  
The variational size of the pair $r_0$ changes by less than 3\% over the entire range of $\lambda$ considered. As explained above, this is because the size of the hexagonal plaquette is already comparable to the intrinsic pair size.  The sensitivity of the pair to the anisotropy of the moiré potential can be seen from the pronounced angular dependence of the charge density, shown in in Fig.~\ref{fig:angular}, where we define the angular density distribution 
\be
\rho(\theta) = \int^{\infty}_{0}rdr\int \dd^2\bfR ~ \left|\psi\left(\bfR ,\bfr\right)\right|^{2}.
\ee
For the simplified pair wave function Eq.~\eqref{eq:var_wavefunction}, this is quantified through the parameter $\Delta$, namely $\rho(\theta) =(1+\Delta\cos 6\theta)^2/[2\pi\,(1+\Delta^2/2)]$; $\Delta$ as a function of $\lambda$ is shown in the inset of Fig.~\ref{fig:params} for the different values of $\nu_m$.

It is tempting to connect our results to the moiré PWC discovered using NQS in Ref.~\cite{smith2026}. That study was restricted to $\nu_m=1/4$ and the range $5 \leq  r_s \leq 15$, where it was found that the electron-liquid to moiré PWC transition occurs for $\lambda \gtrsim 1$ \footnote{The authors of~\cite{smith2026} have now also found a moiré PWC ground state at $\nu_m=1/3$; we thank them for sharing this unpublished work with us.}. The Hartree ansatz for the ordinary WC (the single electron analog of Eq.~\eqref{eq:hartree_wf}) is known to give reliable estimates of the energy at large $r_s$ (within roughly 10\% when compared to more accurate QMC calculations \cite{drummond2009}), and we similarly expect our ansatz Eq.~\eqref{eq:hartree_wf} to provide a reasonable estimate of the PWC energy for $r_s \gg 1$. However, for the range $5 \leq  r_s \leq 15$ considered in \cite{smith2026} it is harder to assess the reliability of the wave function Eq.~\eqref{eq:hartree_wf}. Nevertheless, the results in Fig.~\ref{fig:energies} demonstrate that the qualitative $\lambda$- and $\nu_m$-dependence is very similar from $r_s=120$ down to $r_s=40$, so that a simplified wave function of the type Eq.~\eqref{eq:hartree_wf} may be useful for understanding general features of PWC formation in moiré systems even at intermediate $r_s$. If so, then we conclude that filling fraction $\nu_m=1/3$, which receives the largest energy gain from the superlattice, should be an especially  promising place to look for the moiré PWC.

\section{Quantum geometry}
\label{sec:qg}

In the previous section, we examined how moiré confinement modifies the ground-state energy and the internal structure of the electron pair. In this section, we analyze how quantum geometry affects the orbital and spin structure. In Ref.~\cite{zverevich2026}, it was shown that Berry curvature drives a transition from a PWC state in which the pairs have zero intrinsic orbital angular momentum (and are therefore in a spin singlet state) to a chiral state in which the pairs carry one unit of orbital angular momentum ($m=-1$) and form a spin triplet. Here we investigate how moiré confinement modifies this transition. We determine the critical Berry curvature at which the transition occurs by exact diagonalization of the band-projected pair problem (see Appendix~\ref{app:ed}). In Appendix~\ref{app:var}, we also compare the exact diagonalization results with a perturbative treatment that generalizes the one of Ref.~\cite{zverevich2026} to include the moir\'e potential.  

\begin{figure*}[t!]
\centering
\includegraphics[width=\textwidth]{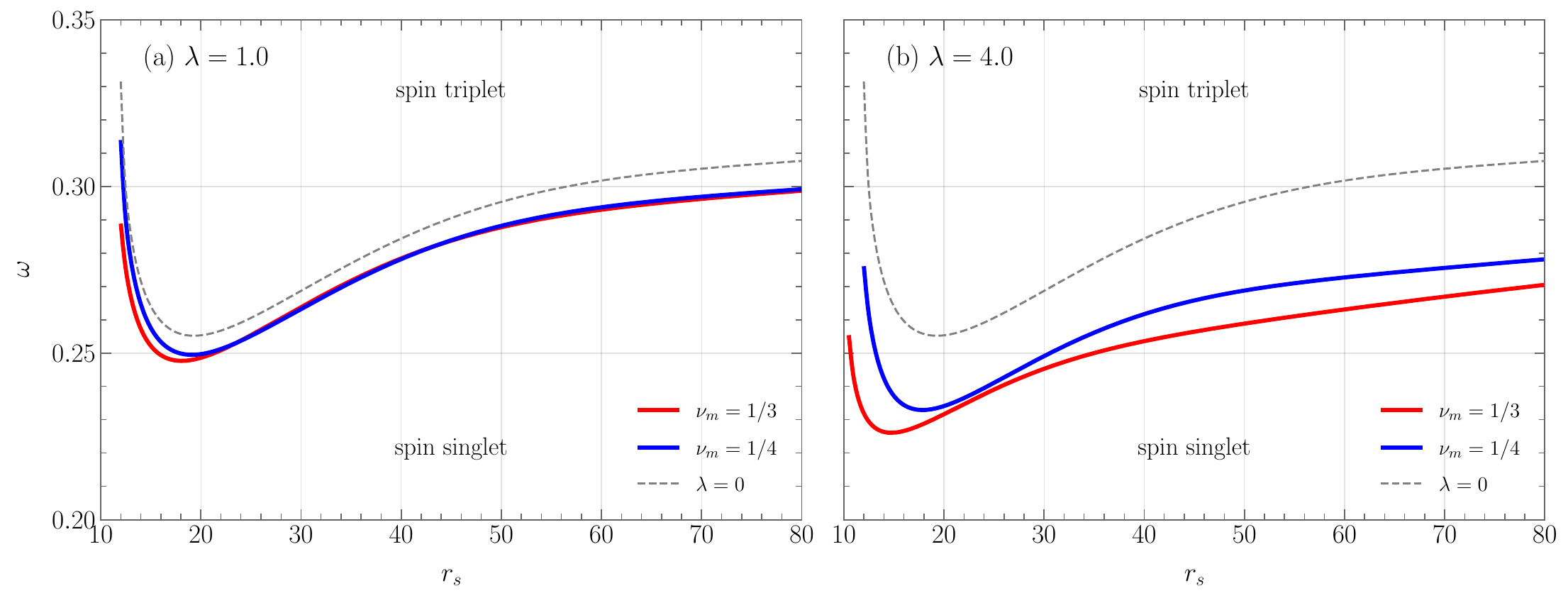}
 \caption{Critical value of the dimensionless Berry curvature $\omega_c$ for the transition between the singlet and triplet pair states as a function of the interaction parameter $r_s$, shown for filling fractions $\nu_m=1/3$ and $1/4$. Both transition curves have a minimum at $r_s \approx 15$--$20$
and lie below the $\lambda = 0$ curve. (a) At $\lambda = 1$, the transition curves for the two
fillings nearly coincide for $r_s \gtrsim 20$. Both curves show the decrease in the $\omega_c$. (b) At $\lambda = 4$,
the transition curves are lower and clearly separated, with $\nu_m = 1/3$ the
lowest over the whole range shown.}

\label{fig:phase_transition}
\end{figure*}

\subsection{Band-projected pair Hamiltonian}
\label{sec:qg-H}

To account for the quantum geometry of the band, we adopt the infinite Chern band model \cite{tan2024}, which has a continuously tunable uniform Berry curvature $\Omega$.  The associated form factors that dress the interactions are expressed via overlaps of Bloch functions as
    \be
    F_{\bfk, \bfk'} =\braket{u_{\bfk}|u_{\bfk^\prime}}= e^{-i\frac{\Omega}{2}\bfk \times \bfk'}e^{-\frac{\Omega}{4}|\bfk - \bfk'|^2}.
    \label{eq:form_factor}
    \ee
The Bloch states of the band are $\Ket{\psi_{\bfk}}=\Ket{\bfk}\otimes\Ket{u_{\bfk}}$, and $\mathcal{P}=\sum_{\bfk}\Ket{\psi_{\bfk}}\Bra{\psi_{\bfk}}$ projects onto the band. Since $e^{i\bfq\cdot\bfr_{i}}$ shifts $\bfk_{i}\to\bfk_{i}+\bfq$ without acting on $\Ket{u_{\bfk_{i}}}$, the form factors Eq.~\eqref{eq:form_factor} give the projection rule
\be
\mathcal{P}e^{i\bfq\cdot\bfr_{i}}\mathcal{P}=\sum_{\bfk_{i}}F_{\bfk_{i}+\bfq,\bfk_{i}}\Ket{\bfk_{i}+\bfq}\Bra{\bfk_{i}}
=e^{-\frac{\Omega}{4}q^{2}}\,e^{i\bfq\cdot\tilde{\bfr}_{i}},
\label{eq:bg_proj}
\ee
for electron $i=a,b$, with $\tilde{\bfr}_{i}=\bfr_{i}+\Omega\,\hat{\bfz}\times\bfk_{i}/2$; the Berry curvature shifts each coordinate by the Berry connection, and the quantum metric smears each Fourier component by a Gaussian. For the pair, the dressed coordinates are $\tilde{\bfR}=\bfR+\mathcal{A}_{c\bfK}$ and $\tilde{\bfr}=\bfr+\mathcal{A}_{r\bfk}$, where $\mathcal{A}_{c/r\,\bfk}=\Omega_{c/r}\,\hat{\bfz}\times\bfk/2$ is the Berry connection, $\Omega_c=\Omega/2$, $\Omega_r=2\Omega$, and $\bfK$ and $\bfk$ are the center-of-mass and relative momenta. They obey $[\tilde{X},\tilde{Y}]=i\Omega_{c}$ and $[\tilde{x},\tilde{y}]=i\Omega_{r}$, and $\tilde{\bfR}$ commutes with $\tilde{\bfr}$. Since the components of $\tilde{\bfr}$ do not commute, we write the Coulomb interaction as a Fourier integral over dressed plane waves, with $2\pi e^{2}/\epsilon q$ the Fourier transform of $e^{2}/\epsilon r$. Applying Eq.~\eqref{eq:bg_proj} to every term of Eq.~\eqref{eq:H}, we obtain the projected pair Hamiltonian
\begin{align}
H_{\Omega}&=\frac{P^{2}}{2M}+\frac{M\omega_{0}^{2}}{2}\left(\tilde{R}^{2}+\Omega_{c}\right)
+\frac{p^{2}}{2\mu}+\frac{\mu\omega_{0}^{2}}{2}\left(\tilde{r}^{2}+\Omega_{r}\right)\nonumber\displaybreak[0]\\
&\quad+\int\frac{d^{2}q}{\left(2\pi\right)^{2}}\,\frac{2\pi e^{2}}{\epsilon q}\,e^{-\frac{\Omega_{r}}{4}q^{2}}\,e^{i\bfq\cdot\tilde{\bfr}}\nonumber\displaybreak[0]\\
&\quad+2v\,e^{-\frac{\Omega}{4}G^{2}}\sum_{\bfG}e^{i\bfG\cdot\tilde{\bfR}}\,\cos\!\left(\frac{\bfG\cdot\tilde{\bfr}}{2}\right),
\label{eq:bg_H}
\end{align}
which reduces to Eq.~\eqref{eq:H} when $\Omega=0$.

\begin{figure}
\centering
\includegraphics[width=\linewidth]{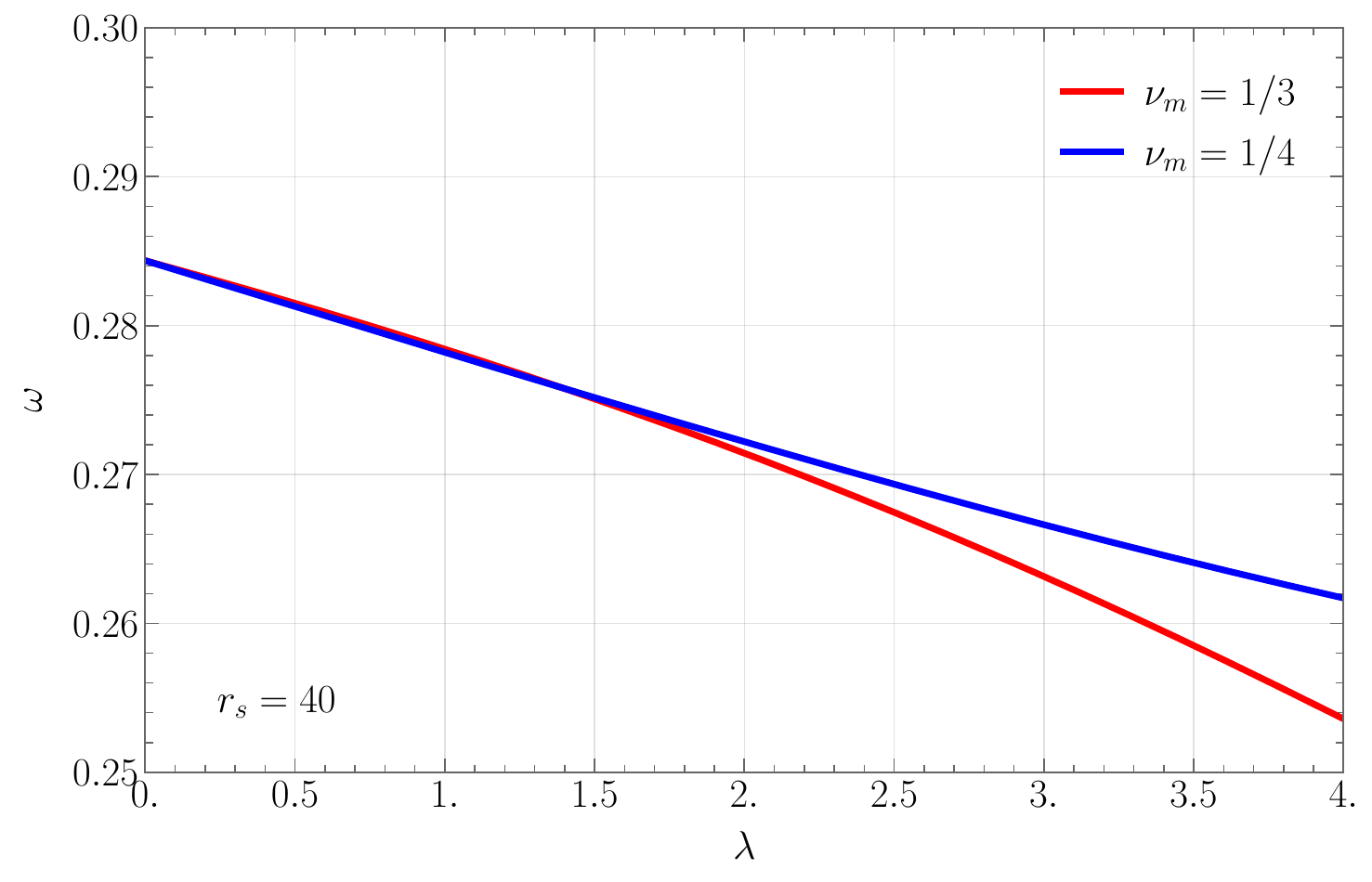}
 \caption{Critical dimensionless Berry curvature $\omega_c$ for the transition between the singlet and triplet pair states as a function of the moiré strength $\lambda$ at fixed $r_s=40$, shown for filling fractions $\nu_m=1/3$ and $\nu_m=1/4$. For both fillings, the critical Berry curvature decreases monotonically with increasing $\lambda$. Filling $\nu_m=1/3$ has the lower transition threshold over most of the displayed range.}
 \label{fig:phase_transition_rs}
\end{figure}

Although the projected Coulomb and moir\'e potentials are no longer functions of position alone, the quadratic part of $H_\Omega$ remains exactly solvable: it is the Fock--Darwin problem~\cite{fock1928,darwin1931} of a parabolic quantum dot with mass $\mu/(1+s^2)$ and confinement frequency $\omega_0$ in a perpendicular effective magnetic field with Larmor frequency $s\,\omega_0$, where $s=\Omega/\ell_{r}^{2}$ and $\ell_r=\sqrt{\hbar/\mu\omega_0}$. Since $\Omega$ has dimensions of area, it is physically more intuitive to quantify the effects of quantum geometry through the dimensionless Berry curvature $\omega = \kappa\Omega/r_s^{3/2}a_B^{*2}$, with the geometric factor $\kappa=(\sqrt{3}/4\pi)^{3/4}$. The natural unit for $\Omega$ in the present problem is set by the $k$-space extent of the localized electronic wave functions in the paired WC, whose $k$-space area is $\sim 1/r_s^{3/2}a_B^{*2}$. In terms of $\omega$, which we use in Figs.~\ref{fig:phase_transition} and~\ref{fig:phase_transition_rs}, $s=\sqrt{\gamma}\,\omega/2\approx1.66\,\omega$. In the Fock--Darwin basis, the projected Coulomb and moir\'e potentials, which are superpositions of dressed plane waves $e^{i\bfq\cdot\tilde{\bfr}}$, have closed-form matrix elements, so that $H_\Omega$ can be diagonalized exactly at any $\Omega$ (see Appendix~\ref{app:ed}).

\subsection{Transition to chiral pairing}
\label{sec:qg-ed}

The product-basis of Fock-Darwin states used in the diagonalization is $\Ket{n_c,l_c}\otimes\Ket{n_r,l_r}$, where $(n_c, l_c)$ and $(n_r, l_r)$ are harmonic oscillator and angular momentum quantum numbers for the center-of-mass and relative parts of the Hamiltonian, respectively. The moir\'e potential conserves $l_c+l_r$ modulo 6, and exchange of the electrons, $\tilde{\bfr}\to-\tilde{\bfr}$, conserves the parity of $l_r$, so $H_\Omega$ is block diagonal. Even (odd) $l_r$ describes spin singlet (spin triplet) pairs. The critical (dimensionless) Berry curvature $\omega_c$ is determined by the crossing of the lowest levels of the $m=0$ singlet and $m=-1$ triplet blocks, labeled by the relative angular momentum of their lowest state at $\lambda=0$.

The resulting phase boundaries are shown in Fig.~\ref{fig:phase_transition}. The moir\'e superlattice lowers the $\omega_c$ for both fillings at every $r_s$ shown, and the boundaries have a minimum at $r_s\approx15$--$20$. At $\lambda=1$ the two fillings nearly coincide for $r_s\gtrsim20$; at $\lambda=4$ they separate, with $\nu_m=1/3$ having the lowest energy throughout. 

The $\lambda$ dependence of $\omega_c$ at the representative value $r_s=40$ is shown in Fig.~\ref{fig:phase_transition}, where it is seen to decreases monotonically with $\lambda$ (by about $11\%$ for $\nu_m=1/3$ and $8\%$ for $\nu_m=1/4$ at $\lambda=4$). We thus find that moir\'e confinement favors chiral pairing, most strongly at $\nu_m=1/3$, which also has the lowest pair energy, though the magnitude of the effect is modest.

\section{Discussion}

In this paper, we have analyzed the interplay of honeycomb moiré confinement and quantum geometry in the formation of PWCs. We have found that the energetically optimal filling fraction is that with one electron for every three moiré minima, $\nu_m=1/3$, with $\nu_m=1/4$ having only a slightly higher energy. For these filling fractions, the size of the honeycomb moiré plaquette is compatible with the natural pair ``size'' in the absence of the moiré. When quantum geometry of the host electronic band is included, we find that the threshold Berry curvature for a singlet-to-chiral-triplet transition of the pair state is decreased by moiré confinement when $\nu_m=1/3$ or $\nu_m=1/4$. The combined effects of the moiré potential and quantum geometry thus tend to stabilize the chiral PWC phase. 

We have not addressed the competition between moiré PWC states and other candidate ground states, most importantly the ordinary WC and homogeneous liquid phases. Since the moiré potential we have chosen is not commensurate with the monatomic WC, one may expect that, for small potential strengths, the WC responds elastically and the energy receives a corresponding perturbative correction only at second order. The effects of the moiré potential and quantum geometry on the homogeneous liquid states---as well as the associated competition with possible PWCs---are harder to assess, and will require more quantitatively accurate methods, such as the recently developed NQS approaches to moiré systems \cite{luo2024ml,li2025,smith2026,khalifa2026,zhang2026} and systems with quantum geometry \cite{valenti2025}.

A natural question is how the moiré PWC responds to doping away from the commensurate fillings. When the doping is small enough, the system will energetically prefer to create defects in the PWC background; if those defects remain bound in pairs, then a superconducting phase seems plausible. We plan to investigate this interesting possibility in future work. 

\section*{AI Use Disclosure}
The authors acknowledge the use of the large language model Claude (Anthropic, models Opus 5.5, Fable 5.2) in this work. Under the authors directions, the model wrote and ran the exact diagonalization code. It assisted with the figure preparation and the proofreading of the final text. The authors take full responsibility for the content of the paper.

\section*{Acknowledgements}

We thank C. Smith, M. A. Morales, Y. Yang, and S. Zhang for valuable discussions and feedback and for sharing their unpublished work with us. This research was supported by the National Science Foundation (NSF) through the University of Wisconsin Materials Research Science and Engineering Center Grant No. DMR-2309000 (I. E. and D. Z.) and NSF Grant No. DMR-2452658 (A. L.). Support for this research was also provided by the Office of the Vice Chancellor for Research and Graduate Education at the University of Wisconsin--Madison with funding from the Wisconsin Alumni Research Foundation, as well as from the University of Wisconsin--Madison (I. E.) and H. I. Romnes Faculty Fellowship (A. L.). D. Z. also acknowledges financial support from the National High Magnetic Field Laboratory
through a Dirac Fellowship. The National High Magnetic
Field Laboratory is supported by the National Science
Foundation through NSF/DMR-2128556 and the State
of Florida. 

\bibliography{paired_crystal_moire}

\newpage

\appendix

\section{Details of exact diagonalization}
\label{app:ed}

We solve the pair problem numerically exactly, both without and with non-trivial band geometry. In both cases we split the pair Hamiltonian as
\be
H=H_{0}+\hat{V}_{C}+\hat{V}_{m},
\label{eq:H_split}
\ee
where $H_{0}$ contains the kinetic energy and the harmonic trap, and $\hat{V}_{C}$ and $\hat{V}_{m}$ are the Coulomb and moir\'e potentials. For $\Omega=0$, these are the corresponding terms of Eq.~\eqref{eq:H}; for $\Omega\neq0$, they are replaced by their band-projected forms presented in Eq.~\eqref{eq:bg_H}. In both cases $H_{0}$ is quadratic in the coordinates and momenta and is solved exactly, $\hat{V}_{C}$ acts only on the relative motion and is isotropic, and $\hat{V}_{m}$ couples the center-of-mass and relative motions.

We therefore work in the eigenbasis of $H_{0}$. It diagonalizes every term except the Coulomb and moir\'e potentials, and it resolves angular momentum, so that the residual $C_{6}$ symmetry left by the superlattice becomes manifest as a block structure. The basis states factorize as
\be
\begin{aligned}\Ket{n_{c},l_{c};n_{r},l_{r}}&=\Ket{n_{c},l_{c}}\otimes\Ket{n_{r},l_{r}}, \\
\langle \bfR, \bfr | n_{c},l_{c};n_{r},l_{r} \rangle&=\phi_{n_{c}l_{c}}^{c}\left(R\right)\frac{e^{il_{c}\theta_{c}}}{\sqrt{2\pi}}\times\phi_{n_{r}l_{r}}^{r}\left(r\right)\frac{e^{il_{r}\theta_{r}}}{\sqrt{2\pi}},
\end{aligned}
\label{eq:ed_basis}
\ee
with radial functions
\be
\phi_{nl}\left(x\right)=\frac{1}{b}\sqrt{\frac{2\,n!}{\left(n+\left|l\right|\right)!}}
 \left(\frac{x}{b}\right)^{\left|l\right|}
 L_{n}^{\left|l\right|}\!\left(\frac{x^{2}}{b^{2}}\right)e^{-\frac{x^{2}}{2b^{2}}},
\label{eq:ed_radial}
\ee
where $b=b_{c}$ or $b_{r}=2b_{c}$ is the oscillator length of the center-of-mass or relative sector. Exchange of the electrons multiplies a basis state by $(-1)^{l_{r}}$, so even (odd) $l_{r}$ describes spin singlets (triplets). In this basis the matrix elements of Eq.~\eqref{eq:H_split} read
\begin{widetext}
\begin{align}
        &\frac{H_{n_{c}n_{c}^{\prime};n_{r}n_{r}^{\prime}}^{l_{c}l_{c}^{\prime};l_{r}l_{r}^{\prime}}}{\hbar\omega_{0}}=\varepsilon_{n_{c}l_{c};n_{r}l_{r}}
         \delta_{n_{c}n_{c}^{\prime}}\delta_{l_{c}l_{c}^{\prime}}\delta_{n_{r}n_{r}^{\prime}}\delta_{l_{r}l_{r}^{\prime}}
        +\left[V_{C}\right]_{n_{r}n_{r}^{\prime}}^{l_{r}}
         \delta_{n_{c}n_{c}^{\prime}}\delta_{l_{c}l_{c}^{\prime}}\delta_{l_{r}l_{r}^{\prime}}
        +\left[V_{m}\right]_{n_{c}n_{c}^{\prime};n_{r}n_{r}^{\prime}}^{l_{c}l_{c}^{\prime};l_{r}l_{r}^{\prime}},
\label{eq:Hmat}
\end{align}
\end{widetext}
where $\hbar\omega_{0}\varepsilon_{n_{c}l_{c};n_{r}l_{r}}$ are the eigenvalues of $H_{0}$, and $[V_{C}]$ and $[V_{m}]$ are the Coulomb and moir\'e matrix elements in units of $\hbar\omega_{0}$. The lengths $b_{c,r}$, the energies $\varepsilon$, and the matrix elements will be specified differently for $\Omega=0$ in Sec.~\ref{app:ed-0} and for $\Omega\neq0$ in Sec.~\ref{app:ed-bg}.
The three terms have a clear hierarchy of selection rules. $H_{0}$ is diagonal. The Coulomb interaction conserves $l_{c}$ and $l_{r}$ separately. The moir\'e potential mixes both sectors, but not freely: summing the six first-shell vectors of the hexagonal superlattice enforces $\Delta\left(l_{c}+l_{r}\right)\equiv0 \pmod 6$, while its symmetry under exchange of the two electrons restricts it to even $\Delta l_{r}$. The Hamiltonian is thus block diagonal in $\left(l_{c}+l_{r}\right)\bmod 6$ and in the parity of $l_{r}$, i.e., in the spin. For $\Omega=0$, the ground state lies in the singlet block with $l_{c}+l_{r}\equiv0$, which is also the symmetry of the variational state used in the main text. The cost of the calculation is set by the shell cutoff needed for convergence. Both strong Coulomb repulsion and deep moir\'e push weight into high shells---the former by displacing the relative density away from the origin, the latter by sharpening it around the potential minima---so convergence has to be checked separately at each $\lambda$ and $\Omega$.

\subsection{Without band geometry}
\label{app:ed-0}

For $\Omega=0$, $H_{0}$ is the isotropic oscillator of Eq.~\eqref{eq:H}, $\hat{V}_{C}=e^{2}/\epsilon r$, and $\hat{V}_{m}=V_{m}(\bfR+\bfr/2)+V_{m}(\bfR-\bfr/2)$. The basis lengths are the oscillator lengths of the trap,
\be
b_{c}=\ell_{c}=\sqrt{\frac{\hbar}{M\omega_{0}}},\qquad
b_{r}=\ell_{r}=\sqrt{\frac{\hbar}{\mu\omega_{0}}}=2\ell_{c}.
\label{eq:osc-lengths}
\ee
The diagonal energies and the Coulomb and moir\'e matrix elements are
\be
\begin{aligned}
\varepsilon_{n_{c}l_{c};n_{r}l_{r}}&=2(n_{c}+n_{r})+\left|l_{c}\right|+\left|l_{r}\right|+2,\\
\left[V_{C}\right]&=g_{r}\left[V_{C}^{(0)}\right],\qquad\left[V_{m}\right]=g_{m}\left[V_{m}^{(0)}\right],
\end{aligned}
\label{eq:eps0}
\ee
with the couplings
\be
g_{r}=\frac{e^{2}/\epsilon\ell_{r}}{\hbar\omega_{0}},\qquad
g_{m}=\frac{v}{\hbar\omega_{0}},
\label{eq:couplings}
\ee
and the dimensionless elements $[V_{C}^{(0)}]$ and $[V_{m}^{(0)}]$ derived below.

\begin{widetext}
For the Coulomb matrix elements,
    \begin{equation}
    \begin{aligned}
        \Bra{n_{c},l_{c};n_{r},l_{r}}\frac{e^2}{\epsilon\hbar\omega_0 r}\Ket{n_{c}^{\prime},l_{c}^{\prime};n_{r}^{\prime},l_{r}^{\prime}} &= \delta_{n_c,n_c^{\prime}}\delta_{l_c,l_c^{\prime}}\Bra{n_{r},l_{r}}\frac{e^2}{\epsilon\hbar\omega_0 r}\Ket{n_{r}^{\prime},l_{r}^{\prime}}\\
        &=\frac{e^2}{\epsilon\hbar\omega_0}\delta_{n_c,n_c^{\prime}}\delta_{l_c,l_c^{\prime}}\int_0^\infty dr \phi_{n_r l_r}\left(r\right) \phi_{n_r^{\prime} l_r^{\prime}}\left(r\right) =g_{r}\left[V_{C}^{(0)}\right]_{n_{r}n_{r}^{\prime}}^{l_{r}}\delta_{n_{c}n_{c}^{\prime}}\delta_{l_{c}l_{c}^{\prime}}\delta_{l_{r}l_{r}^{\prime}},
    \end{aligned}
    \end{equation}
where we obtain
    \begin{equation}
    \begin{aligned}
        \left[V_{C}^{(0)}\right]_{n,n^{\prime}}^{l} &= 2\sqrt{\frac{n!n^{\prime}!}{\left(n+\left|l\right|\right)!\left(n^{\prime}+\left|l\right|\right)!}}\int_{0}^{\infty}dx~x^{2\left|l\right|}L_{n}^{\left|l\right|}\left(x^{2}\right)L_{n^{\prime}}^{\left|l\right|}\left(x^{2}\right)e^{-x^{2}}\\
        &=2\sqrt{\frac{n!n^{\prime}!}{\left(n+\left|l\right|\right)!\left(n^{\prime}+\left|l\right|\right)!}}\int_{0}^{\infty}dx~x^{2\left|l\right|}\sum_{k=0}^{n}\begin{pmatrix}
        n+\left|l\right| \\
        n-k
        \end{pmatrix}
        \frac{\left(-1\right)^{k}}{k!}x^{2k}\sum_{k^{\prime}=0}^{n^{\prime}}\begin{pmatrix}
        n^{\prime}+\left|l\right|\\
        n^{\prime}-k^{\prime}
        \end{pmatrix}
        \frac{\left(-1\right)^{k^{\prime}}}{k^{\prime}!}x^{2k^{\prime}}e^{-x^{2}}\\
        &=2\sqrt{\frac{n!n^{\prime}!}{\left(n+\left|l\right|\right)!\left(n^{\prime}+\left|l\right|\right)!}}\sum_{k,k^{\prime}=0}^{n,n^{\prime}}\begin{pmatrix}
        n+\left|l\right|\\
        n-k
        \end{pmatrix}\begin{pmatrix}
        n^{\prime}+\left|l\right|\\
        n^{\prime}-k^{\prime}
        \end{pmatrix}\frac{\left(-1\right)^{k+k^{\prime}}}{k!k^{\prime}!} \int_{0}^{\infty}dx~x^{2\left(\left|l\right|+k+k^{\prime}\right)}e^{-x^{2}}
    \end{aligned}
    \end{equation}
and finally
    \begin{equation}
        \left[V_{C}^{(0)}\right]_{n_{r}n_{r}^{\prime}}^{l_{r}}=\sqrt{\frac{n_r!n_r^{\prime}!}{\left(n_r+\left|l_r\right|\right)!\left(n_r^{\prime}+\left|l_r\right|\right)!}}\sum_{k,k^{\prime}=0}^{n_r,n_r^{\prime}}\begin{pmatrix}
        n_r+\left|l_r\right|\\
        n_r-k
        \end{pmatrix}\begin{pmatrix}
        n_r^{\prime}+\left|l_r\right|\\
        n_r^{\prime}-k^{\prime}
        \end{pmatrix}\frac{\left(-1\right)^{k+k^{\prime}}}{k!k^{\prime}!} \Gamma\left(\left|l_r\right|+k+k^{\prime}+1/2\right).
    \label{eq:VC0}
    \end{equation}
For the moiré matrix elements,
    \begin{equation}
        V_{m}\left(\bfR+\frac{\bfr}{2}\right)+V_{m}\left(\bfR-\frac{\bfr}{2}\right)=\sum_{\bfG}ve^{i\bfG\cdot\bfR}\left[e^{+i\frac{\bfG\cdot\bfr}{2}}+e^{-i\frac{\bfG\cdot\bfr}{2}}\right]=\sum_{\bfG}2ve^{i\bfG\cdot\bfR}\cos\left(\frac{\bfG\cdot\bfr}{2}\right)
    \end{equation}
and
    \begin{equation}
        \begin{aligned}
            \left[V_{m}^{(0)}\right]_{n_{c}n_{c}^{\prime};n_{r}n_{r}^{\prime}}^{l_{c}l_{c}^{\prime};l_{r}l_{r}^{\prime}} &=\Bra{n_{c},l_{c};n_{r},l_{r}}\sum_{\bfG}e^{i\bfG\cdot\bfR}\,2\cos\left(\frac{\bfG\cdot\bfr}{2}\right)\Ket{n_{c}^{\prime},l_{c}^{\prime};n_{r}^{\prime},l_{r}^{\prime}} \\
            &= \sum_{\bfG}\Bra{n_{c},l_{c}}e^{i\bfG\cdot\bfR}\Ket{n_{c}^{\prime},l_{c}^{\prime}}\times\Bra{n_{r},l_{r}}2\cos\left(\frac{\bfG\cdot\bfr}{2}\right)\Ket{n_{r}^{\prime},l_{r}^{\prime}}.
        \end{aligned}
    \end{equation}
    We begin by evaluating $\Bra{n_{r},l_{r}} \sum_{\bfG} e^{i\bfG\cdot\bfr/2}\Ket{n_{r}^{\prime},l_{r}^{\prime}}$,
    \begin{equation}
    \begin{aligned}
        \Bra{n,l} \sum_{\bfG} e^{i\bfG\cdot\bfr/2}\Ket{n^{\prime},l^{\prime}} &=\sum_{\bfG}\int_{0}^{\infty}dx~x\phi_{nl}\left(x\right)\phi_{n^{\prime}l^{\prime}}\left(x\right)\int_{0}^{2\pi}\frac{d\varphi}{2\pi}e^{-i\left(l-l^{\prime}\right)\varphi}e^{i\left(G\ell_{r}/2\right)x\cos\varphi}\\
        &=\sum_{\bfG}i^{l-l^{\prime}}\int_{0}^{\infty}dx~x\phi_{nl}\left(x\right)\phi_{n^{\prime}l^{\prime}}\left(x\right)J_{l-l^{\prime}}\left(\left(G\ell_{r}/2\right)x\right) \\
        &=2\sum_{\bfG}\sqrt{\frac{n!n^{\prime}!}{\left(n+\left|l\right|\right)!\left(n^{\prime}+\left|l^{\prime}\right|\right)!}} \\
        &\qquad \times\sum_{k,k^{\prime}=0}^{n,n^{\prime}}
        \begin{pmatrix}
        n+\left|l\right|\\
        n-k
        \end{pmatrix}
        \begin{pmatrix}
        n^{\prime}+\left|l^{\prime}\right|\\
        n^{\prime}-k^{\prime}
        \end{pmatrix}
        i^{l-l^{\prime}}\frac{\left(-1\right)^{k+k^{\prime}}}{k!k^{\prime}!}\int_{0}^{\infty}dxx^{2\left(k+k^{\prime}\right)+\left|l\right|+\left|l^{\prime}\right|+1}J_{l-l^{\prime}}\left(\left(G\ell_{r}/2\right)x\right)e^{-x^{2}}.
    \end{aligned}
    \end{equation}
Using
    \begin{equation}
        \int_{0}^{\infty}dxe^{-x^{2}}x^{b}J_{n}\left(ax\right)=\left(-1\right)^{\max\left(0,-n\right)}\frac{a^{\left|n\right|}}{2^{\left|n\right|+1}}\frac{\Gamma\left(\frac{b+\left|n\right|+1}{2}\right)}{\Gamma\left(\left|n\right|+1\right)}{}_{1}F_{1}\left(\frac{b+\left|n\right|+1}{2};\left|n\right|+1;-\frac{a^{2}}{4}\right),\quad b\geq0,n\in\mathbb{Z},a\geq0,
    \end{equation}
we find that the Bessel function integral evaluates to
    \begin{multline}
        6\delta_{(l-l^{\prime})\bmod 6,0}\sqrt{\frac{n!n^{\prime}!}{\left(n+\left|l\right|\right)!\left(n^{\prime}+\left|l^{\prime}\right|\right)!}}i^{l-l^{\prime}}\left(-1\right)^{\max\left(0,l^{\prime}-l\right)}\sum_{k,k^{\prime}=0}^{n,n^{\prime}}\begin{pmatrix}
        n+\left|l\right|\\
        n-k
        \end{pmatrix}\begin{pmatrix}
        n^{\prime}+\left|l^{\prime}\right|\\
        n^{\prime}-k^{\prime}
        \end{pmatrix}\frac{\left(-1\right)^{k+k^{\prime}}}{k!k^{\prime}!}\\
        \times \frac{\left(G\ell_{r}/2\right)^{\left|l-l^{\prime}\right|}}{2^{\left|l-l^{\prime}\right|}}\frac{\Gamma\left(1+k+k^{\prime}+\frac{\left|l\right|+\left|l^{\prime}\right|+\left|l-l^{\prime}\right|}{2}\right)}{\Gamma\left(|l-l^{\prime}|+1\right)}{}_{1}F_{1}\left(1+k+k^{\prime}+\frac{\left|l\right|+\left|l^{\prime}\right|+\left|l-l^{\prime}\right|}{2};|l-l^{\prime}|+1;-\frac{\left(G\ell_{r}/2\right)^{2}}{4}\right).
    \end{multline}
Introducing the dimensionless function
\begin{multline}
    F_{n,n^{\prime}}^{l,l^{\prime}}\left(x\right)=\sqrt{\frac{n!n^{\prime}!}{\left(n+\left|l\right|\right)!\left(n^{\prime}+\left|l^{\prime}\right|\right)!}}i^{l-l^{\prime}}\left(-1\right)^{\max\left(0,l^{\prime}-l\right)}\sum_{k,k^{\prime}=0}^{n,n^{\prime}}\begin{pmatrix}
    n+\left|l\right|\\
    n-k
    \end{pmatrix}\begin{pmatrix}
    n^{\prime}+\left|l^{\prime}\right|\\
    n^{\prime}-k^{\prime}
    \end{pmatrix}\frac{\left(-1\right)^{k+k^{\prime}}}{k!k^{\prime}!}\\
    \times\frac{x^{\left|l-l^{\prime}\right|}}{2^{\left|l-l^{\prime}\right|}}\frac{\Gamma\left(1+k+k^{\prime}+\frac{\left|l\right|+\left|l^{\prime}\right|+\left|l-l^{\prime}\right|}{2}\right)}{\Gamma\left(\left|l-l^{\prime}\right|+1\right)}{}_{1}F_{1}\left(1+k+k^{\prime}+\frac{\left|l\right|+\left|l^{\prime}\right|+\left|l-l^{\prime}\right|}{2};\left|l-l^{\prime}\right|+1;-\frac{x^{2}}{4}\right).
\label{eq:F0}
\end{multline}
The Bessel integral is thus compactly written as $6\delta_{\left(l-l^{\prime}\right)\bmod 6,0}F_{n,n^{\prime}}^{l,l^{\prime}}\left(G\ell_{r}/2\right)$.
For the two-particle matrix element, both the center-of-mass factor $e^{i\bfG\cdot\bfR}$ and the relative factor have the argument $G\ell_{c}=G\ell_{r}/2$, since $\ell_{c}/\ell_{r}=\sqrt{\mu/M}=1/2$. With $\Delta l_{c,r}=l_{c,r}-l_{c,r}^{\prime}$, we finally obtain
\be
    \left[V_{m}^{(0)}\right]_{n_{c}n_{c}^{\prime};n_{r}n_{r}^{\prime}}^{l_{c}l_{c}^{\prime};l_{r}l_{r}^{\prime}}
    = 6\mathcal{S}\left(\Delta l_{c},\Delta l_{r}\right)F_{n_{c},n_{c}^{\prime}}^{l_{c},l_{c}^{\prime}}\left(\frac{G\ell_{r}}{2}\right)F_{n_{r},n_{r}^{\prime}}^{l_{r},l_{r}^{\prime}}\left(\frac{G\ell_{r}}{2}\right),
\label{eq:Vm0}
\ee
where
    \be
    \mathcal{S}\left(\Delta l_{c},\Delta l_{r}\right)=\frac{1+\left(-1\right)^{\Delta l_{r}}}{6}\sum_{n=0}^{5}e^{-i\left(\Delta l_{c}+\Delta l_{r}\right)\pi n/3}=\left[1+\left(-1\right)^{\Delta l_{r}}\right]\delta_{\left(\Delta l_{c}+\Delta l_{r}\right)\bmod 6,0}.
    \label{eq:Aang}
    \ee
\end{widetext}

\subsection{With band geometry}
\label{app:ed-bg}

Here we give the details of the exact diagonalization of the band-projected pair Hamiltonian in Eq.~\eqref{eq:bg_H} of Sec.~\ref{sec:qg-H}. It has the form of Eq.~\eqref{eq:H_split}, with $H_{0}$ its first line and $\hat{V}_{C}$ and $\hat{V}_{m}$ the projected Coulomb and moir\'e potentials in the last two lines.

\paragraph*{Fock-Darwin basis.}
Although the projected Coulomb and moir\'e potentials are no longer functions of position alone, the quadratic part of $H_\Omega$, its first line, remains exactly solvable. With $L_{z}=xp_{y}-yp_{x}$, one has
\be
\tilde{r}^{2}=r^{2}-\frac{\Omega_{r}}{\hbar}L_{z}+\frac{\Omega_{r}^{2}}{4\hbar^{2}}p^{2},
\ee
so the quadratic part of the relative motion becomes
\be
\begin{aligned}
&\frac{p^{2}}{2\mu}+\frac{\mu\omega_{0}^{2}}{2}\left(\tilde{r}^{2}+\Omega_{r}\right)\\
&\qquad=\left(1+s^{2}\right)\frac{p^{2}}{2\mu}+\frac{\mu\omega_{0}^{2}}{2}r^{2}-s\,\omega_{0}L_{z}+s\,\hbar\omega_{0},
\end{aligned}
\label{eq:bg_FD}
\ee
with $s=\Omega/\ell_{r}^{2}$ and $\ell_r=\sqrt{\hbar/\mu\omega_0}$, and likewise for the center of mass with the same $s$. This is the Fock-Darwin problem~\cite{fock1928,darwin1931} of a parabolic quantum dot with mass $\mu/(1+s^2)$ and confinement frequency $\omega_0$ in a perpendicular magnetic field with Larmor frequency $s\,\omega_0$. A uniform Berry curvature thus acts on the trapped pair as an effective magnetic field. Its eigenstates $\Ket{n,l}$, with radial quantum number $n$ and angular momentum $l$, are the oscillator states of Eq.~\eqref{eq:ed_radial} with lengths $b_{c,r}=\ell_{c,r}(1+s^{2})^{1/4}$, and their energies are
\be
\hbar\omega_{0}\left[\sqrt{1+s^{2}}\,(2n+|l|+1)-s\,l+s\right].
\label{eq:bg_FD_energy}
\ee

In this basis, the Hamiltonian matrix takes the form of Eq.~\eqref{eq:Hmat}, with
\begin{align}
\varepsilon_{n_{c}l_{c};n_{r}l_{r}}&=\sqrt{1+s^{2}}\left(2(n_{c}+n_{r})+\left|l_{c}\right|+\left|l_{r}\right|+2\right)\nonumber\\
&\quad-s\left(l_{c}+l_{r}\right)+2s,\nonumber\displaybreak[0]\\
\left[V_{C}\right]&=\frac{g_{r}\left[V_{C}^{(\Omega)}\right]}{\left(1+s^{2}\right)^{1/4}},\qquad\left[V_{m}\right]=g_{m}\left[V_{m}^{(\Omega)}\right],
\label{eq:bg_Hmat}
\end{align}
with $g_{r}$ and $g_{m}$ of Eq.~\eqref{eq:couplings}. The band geometry enters the dimensionless elements $[V_{C}^{(\Omega)}]$ and $[V_{m}^{(\Omega)}]$, given below, through $t=s/\sqrt{1+s^{2}}=\Omega/b_{r}^{2}$. In terms of the $\omega$ of Fig.~\ref{fig:phase_transition}, $s=\sqrt{\gamma}\,\omega/2$.

The selection rules of Sec.~\ref{app:ed} hold because $\tilde{\bfR}$ and $\tilde{\bfr}$ rotate as vectors and $\tilde{\bfr}$ changes sign under exchange of the electrons, so that $\hat{V}_{C}$ remains isotropic and $\hat{V}_{m}$ symmetric under exchange. The Hamiltonian is thus block diagonal in $(l_{c}+l_{r})\bmod 6$ and in the parity of $l_{r}$ (even for the spin singlet, odd for the triplet), with real matrix elements. The Berry curvature breaks time-reversal symmetry, through $-s(l_{c}+l_{r})$ and through the functions $\mathcal{F}$ of Eq.~\eqref{eq:bg_F}, so the blocks $l_{c}+l_{r}\equiv\pm L$, degenerate at $\Omega=0$, are diagonalized separately (Sec.~\ref{sec:qg-ed}).

Because $l_r$ itself is not conserved for $\lambda\neq0$, we label each block by the relative angular momentum $m$ of its lowest state at $\lambda=0$, where $l_c=0$. With this labeling, the $m=0$ singlet block is $l_c+l_r\equiv0$, and the $m=-1$ triplet block is $l_c+l_r\equiv-1\pmod 6$. Since $H_\Omega$ is not a kinetic energy plus a real local potential, its ground state can leave the singlet block. The critical curvature $\omega_c$ is the crossing of the lowest levels of the $m=0$ and $m=-1$ blocks.

\paragraph*{Dressed plane waves.} 
The projected Coulomb and moir\'e potentials are superpositions of dressed plane waves $e^{i\bfq\cdot\tilde{\bfr}}$, whose matrix elements in the Fock-Darwin basis are most easily obtained with circular ladder operators. For one coordinate (label $c$ or $r$ suppressed, length $b$), $a_{\pm}=(a_{x}\mp ia_{y})/\sqrt{2}$, with $a_{x}=(x/b+ibp_{x}/\hbar)/\sqrt{2}$ and $a_{y}=(y/b+ibp_{y}/\hbar)/\sqrt{2}$, so that $L_{z}/\hbar=a_{+}^{\dagger}a_{+}-a_{-}^{\dagger}a_{-}$ and
\be
\Ket{n,l}=\left(-1\right)^{n}\Ket{n_{+}}\otimes\Ket{n_{-}},\qquad n_{\pm}=n+\frac{\left|l\right|\pm l}{2},
\label{eq:bg_npm}
\ee
where the sign matches the convention $L_{n}^{|l|}(0)>0$ of Eq.~\eqref{eq:ed_radial}. The dressed coordinates are linear in the ladder operators,
\be
\begin{aligned}
\tilde{x}+i\tilde{y}&=b\left[\left(1+t\right)a_{-}+\left(1-t\right)a_{+}^{\dagger}\right],\\
t&=\frac{s}{\sqrt{1+s^2}}=\frac{\Omega}{b_r^2},
\end{aligned}
\label{eq:bg_dressed}
\ee
with the same $t$ for both coordinates. Writing $\bfq=q\left(\cos\varphi_{\bfq},\sin\varphi_{\bfq}\right)$, the exponent of a dressed plane wave therefore splits into one term for each circular mode,
\be
\begin{aligned}
i\bfq\cdot\tilde{\bfr}&=\sum_{\sigma=\pm}\left(\alpha_{\sigma}a_{\sigma}^{\dagger}-\alpha_{\sigma}^{*}a_{\sigma}\right),\\
\alpha_{\pm}&=\frac{i}{2}\left(1\mp t\right)qb\,e^{\mp i\varphi_{\bfq}}.
\end{aligned}
\label{eq:bg_exponent}
\ee
Since the two modes commute, the dressed plane wave factorizes exactly into a product of displacement operators, which the Baker--Campbell--Hausdorff formula brings to normal order,
\be
\begin{aligned}
e^{i\bfq\cdot\tilde{\bfr}}&=D_{+}\left(\alpha_{+}\right)D_{-}\left(\alpha_{-}\right),\\
D\left(\alpha\right)&\equiv e^{\alpha a^{\dagger}-\alpha^{*}a} = e^{-\frac{|\alpha|^{2}}{2}}\,e^{\alpha a^{\dagger}}\,e^{-\alpha^{*}a}.
\end{aligned}
\label{eq:bg_DD}
\ee
Expanding both exponentials between occupation-number states and resumming into a Laguerre polynomial gives~\cite{cahill1969}
\be
\begin{aligned}
d_{n_{1}n_{2}}\left(\alpha\right)&\equiv\Bra{n_{1}}D\left(\alpha\right)\Ket{n_{2}}\\
&=\sqrt{\frac{n_{2}!}{n_{1}!}}\,\alpha^{n_{1}-n_{2}}e^{-\frac{|\alpha|^{2}}{2}}L_{n_{2}}^{n_{1}-n_{2}}\left(|\alpha|^{2}\right)
\end{aligned}
\label{eq:bg_d}
\ee
for $n_{1}\geq n_{2}$, and $d_{n_{1}n_{2}}(\alpha)=d_{n_{2}n_{1}}(-\alpha)^{*}$ for $n_{1}<n_{2}$, since $D^{\dagger}(\alpha)=D(-\alpha)$. With Eq.~\eqref{eq:bg_npm}, the matrix element of a dressed plane wave is
\be
\Bra{n,l}e^{i\bfq\cdot\tilde{\bfr}}\Ket{n^{\prime},l^{\prime}}=e^{-i\left(l-l^{\prime}\right)\varphi_{\bfq}}\,\mathcal{F}_{n,n^{\prime}}^{l,l^{\prime}}\left(qb;t\right),
\label{eq:bg_pw}
\ee
with
\be
\begin{aligned}
\mathcal{F}_{n,n^{\prime}}^{l,l^{\prime}}\left(x;t\right)&=\left(-1\right)^{n+n^{\prime}}d_{n_{+}n_{+}^{\prime}}\!\left(\tfrac{i}{2}\left(1-t\right)x\right)\\
&\quad\times d_{n_{-}n_{-}^{\prime}}\!\left(\tfrac{i}{2}\left(1+t\right)x\right),
\end{aligned}
\label{eq:bg_F}
\ee
a product of two Laguerre polynomials, which reduces to the function $F_{n,n^{\prime}}^{l,l^{\prime}}(x)$ of Eq.~\eqref{eq:F0} in Appendix~\ref{app:ed-0} at $t=0$. Integrating Eq.~\eqref{eq:bg_pw} against the Fourier factors of Eq.~\eqref{eq:bg_H} gives the Coulomb and moir\'e matrix elements in closed form, as follows.

\begin{widetext}

For the Coulomb term, the angular integral enforces $l_{r}=l_{r}^{\prime}$. With $x=qb_{r}$, $\rho=(1-t)/(1+t)$, and $\Delta n=n_{r}-n_{r}^{\prime}\geq0$,
\begin{equation}
\begin{aligned}
\left[V_{C}^{(\Omega)}\right]_{n_{r}n_{r}^{\prime}}^{l_{r}}&=\int_{0}^{\infty}dx\,e^{-\frac{t}{2}x^{2}}\mathcal{F}_{n_{r},n_{r}^{\prime}}^{l_{r},l_{r}}\left(x;t\right)\\
&=\frac{1}{1+t}\sqrt{\frac{n_{+}^{\prime}!\,n_{-}^{\prime}!}{n_{+}!\,n_{-}!}}\sum_{k,k^{\prime}=0}^{n_{+}^{\prime},n_{-}^{\prime}}\begin{pmatrix}
n_{+}^{\prime}+\Delta n\\
n_{+}^{\prime}-k
\end{pmatrix}\begin{pmatrix}
n_{-}^{\prime}+\Delta n\\
n_{-}^{\prime}-k^{\prime}
\end{pmatrix}\frac{\left(-1\right)^{k+k^{\prime}}}{k!\,k^{\prime}!}\,\Gamma\left(\Delta n+k+k^{\prime}+1/2\right)\rho^{\Delta n+2k},
\end{aligned}
\label{eq:bg_VC}
\end{equation}
which is symmetric in $n_{r}\leftrightarrow n_{r}^{\prime}$ and reduces to Eq.~\eqref{eq:VC0} at $t=0$. The factor $(1+s^{2})^{-1/4}$ in Eq.~\eqref{eq:bg_Hmat} comes from $e^{2}/\epsilon b_{r}$. For the moir\'e term, $\tilde{\bfR}$ and $\tilde{\bfr}$ commute, so the matrix element factorizes into center-of-mass and relative parts. Both functions $\mathcal{F}$ then have the argument $x_{G}=Gb_{c}=Gb_{r}/2$, and $e^{-\Omega G^{2}/4}=e^{-tx_{G}^{2}}$. Summing over the two signs of $\bfG\cdot\tilde{\bfr}/2$ and the six first-shell vectors as for $\Omega=0$, we obtain
\begin{equation}
\begin{aligned}
\left[V_{m}^{(\Omega)}\right]_{n_{c}n_{c}^{\prime};n_{r}n_{r}^{\prime}}^{l_{c}l_{c}^{\prime};l_{r}l_{r}^{\prime}}
&=\Bra{n_{c},l_{c};n_{r},l_{r}}e^{-\frac{\Omega}{4}G^{2}}\sum_{\bfG}e^{i\bfG\cdot\tilde{\bfR}}\,2\cos\!\left(\frac{\bfG\cdot\tilde{\bfr}}{2}\right)\Ket{n_{c}^{\prime},l_{c}^{\prime};n_{r}^{\prime},l_{r}^{\prime}}\\
&=e^{-tx_{G}^{2}}\sum_{\bfG}\Bra{n_{c},l_{c}}e^{i\bfG\cdot\tilde{\bfR}}\Ket{n_{c}^{\prime},l_{c}^{\prime}}\Bra{n_{r},l_{r}}2\cos\!\left(\frac{\bfG\cdot\tilde{\bfr}}{2}\right)\Ket{n_{r}^{\prime},l_{r}^{\prime}}\\
&=6\,e^{-tx_{G}^{2}}\mathcal{S}\left(\Delta l_{c},\Delta l_{r}\right)\mathcal{F}_{n_{c},n_{c}^{\prime}}^{l_{c},l_{c}^{\prime}}\left(x_{G};t\right)\mathcal{F}_{n_{r},n_{r}^{\prime}}^{l_{r},l_{r}^{\prime}}\left(x_{G};t\right)\\
&=6\left[1+\left(-1\right)^{\Delta l_{r}}\right]\delta_{\left(\Delta l_{c}+\Delta l_{r}\right)\bmod 6,0}\,e^{-\frac{(1+t)^{2}}{2}x_{G}^{2}}\prod_{j=c,r}\left(-1\right)^{n_{j}+n_{j}^{\prime}}\prod_{\sigma=\pm}i^{\Delta_{j\sigma}}\sqrt{\frac{n_{j\sigma}^{<}!}{n_{j\sigma}^{>}!}}\,y_{\sigma}^{\Delta_{j\sigma}}L_{n_{j\sigma}^{<}}^{\Delta_{j\sigma}}\left(y_{\sigma}^{2}\right),
\end{aligned}
\label{eq:bg_Vm}
\end{equation}
where $y_{\pm}=(1\mp t)x_{G}/2$, $\Delta_{j\sigma}=|n_{j\sigma}-n_{j\sigma}^{\prime}|$, and $n_{j\sigma}^{<}$ ($n_{j\sigma}^{>}$) is the smaller (larger) of $n_{j\sigma}$ and $n_{j\sigma}^{\prime}$ [Eq.~\eqref{eq:bg_npm}]. Since $\mathcal{S}$ allows only even $\Delta l_{c}$ and $\Delta l_{r}$, every element is real, and at $\Omega=0$ Eq.~\eqref{eq:bg_Vm} reduces to Eq.~\eqref{eq:Vm0}.
\end{widetext}

\paragraph*{Numerical details.} We truncate each coordinate at the shell $2n+|l|\le N$, with $N_c=7$ and $N_r=35$ for the center-of-mass and relative motions. Increasing the cutoff to $(N_c,N_r)=(25,60)$ changes the thresholds in Fig.~\ref{fig:phase_transition} by less than $4\times10^{-4}$, and $(12,40)$ changes those in Fig.~\ref{fig:phase_transition_rs} by less than $5\times10^{-5}$. At $(N_c,N_r)=(7,35)$ each block contains about $2\times10^{3}$ states. At $\lambda=0$ the center of mass decouples, and only the relative motion is diagonalized.

\section{Perturbative treatment with the variational wave function}
\label{app:var}

Expanding the projected Hamiltonian in Eq.~\eqref{eq:bg_H} to leading order in $\Omega$ gives the quantum geometry correction to the pair Hamiltonian in Eq.~\eqref{eq:H},
\be
\Delta H
=\mathcal{A}_{c\bfK}\cdot\nabla_{\bfR}V
+\mathcal{A}_{r\bfk}\cdot\nabla_{\bfr}V
+\frac{\Omega_{c}}{4}\nabla_{\bfR}^{2}V
+\frac{\Omega_{r}}{4}\nabla_{\bfr}^{2}V,
\label{eq:berry_H}
\ee
where $\mathcal{A}_{c\bfK}$ and $\mathcal{A}_{r\bfk}$ are the Berry connections defined in Sec.~\ref{sec:qg-H}, and $V$ is the total potential energy in Eq.~\eqref{eq:H}, including the moiré terms. The first two terms in Eq.~\eqref{eq:berry_H} are the Berry curvature corrections and are linear in the momentum operators. The last two terms arise from the quantum metric, depend only on the coordinates, and therefore modify the interaction potential.

We highlight that the perturbative Hamiltonian in Eq.~\eqref{eq:berry_H}, which arises from the band-projected interactions, has a relatively general form. The same form also appears in bands with nonuniform Berry curvature and quantum metric. For example, one can consider the more general $\lambda_N$-jellium model of Ref.~\cite{desrochers2026}, which comprises $N$ bands and interpolates between the $\lambda$-jellium~\cite{soejima2025} ($N=2$) and infinite Chern band~\cite{tan2024} ($N=\infty$) models. Expanding the form factors that arise from projection onto its lowest band to linear order in $\Omega$ yields formulas with the same structure as Eq.~\eqref{eq:berry_H}.

In this appendix, we restrict the analysis of the quantum geometry effects to this perturbative level. In Ref.~\cite{zverevich2026} it was shown that the perturbative corrections are sufficient to semi-quantitatively capture the transition to chiral pairing with increasing $\Omega$. At this level of approximation, it is also sufficient to work with the variational pair wave function in Eq.~\eqref{eq:var_wavefunction}, with the relative part generalized to $\varphi_m(\bfr) = \varphi(r,\theta) e^{im\theta}$ to allow for nonzero angular momentum pairing. For nonzero $m$, the variational energy acquires the rotational kinetic energy, $E_0 \to E_0^{(m)} = E_0 + \hbar^2 m^2 (1 + \xi^2/r_0^2)/2\mu r_0^2$.

Because the honeycomb moiré potential reduces the continuous rotational symmetry to $C_{6}$, the relative angular momentum $m$ is no longer a good quantum number, and $\varphi_m(\bfr)$ is not itself an angular momentum eigenstate for $\Delta \neq 0$, since
\be
(1+\Delta\cos6\theta)e^{im\theta} = e^{im\theta} +\frac{\Delta}{2}e^{i(m+6)\theta} +\frac{\Delta}{2}e^{i(m-6)\theta}.
\ee
The hexagonal modulation thus mixes angular-momentum components differing by multiples of six. Nevertheless, we label each state by the angular-momentum component from which it continuously evolves as $\Delta$ is turned on. In particular, the two lowest states of interest are referred to as the $m=0$ and $m=-1$ states, the latter of which was found to be the lowest-energy pairing state for sufficiently large $\Omega$~\cite{zverevich2026}. Finally, because the mixing occurs only between $m$ and $m+6n$ within the ansatz of Eq.~\eqref{eq:var_wavefunction}, all angular-momentum components of a given state have the same parity under exchange, $\mathbf{r}\rightarrow-\mathbf{r}$. Therefore, the $m=0$ state has even spatial parity and corresponds to a spin-singlet pair, whereas the $m=-1$ state has odd spatial parity and corresponds to a spin-triplet pair.

The first-order quantum-geometric correction to $E_0^{(m)}$ is obtained by taking the expectation value of Eq.~\eqref{eq:berry_H} in the state of Eq.~\eqref{eq:var_wavefunction}, including the angular momentum factor $e^{im\theta}$, which gives
\begin{widetext}
\be
\begin{aligned}
    & \Delta E^{(m)}_{\Omega}=\frac{\Omega_r}{4}\Bigg\{\frac{e^2}{\epsilon r^3_0}\left(1 + \frac{3\xi^2}{r^2_0}\right)+2\mu\omega_0^2-
6G^2
v\,
e^{-\frac{G^{2}\sigma^{2}}{2}}
\Biggl[
J^{\text{c}}_{0}
\left(\frac{Gr_{0}}{2}\right)
-
\frac{2\Delta}
{1+\Delta^{2}/2}
J^{\text{c}}_{6}
\left(\frac{Gr_{0}}{2}\right)
+
\frac{\Delta^{2}/2}
{1+\Delta^{2}/2}
J^{\text{c}}_{12}
\left(\frac{Gr_{0}}{2}\right)
\Biggr]\Bigg\} 
\\
& + \frac{\Omega_cM\omega_0^2}{2} + 
\frac{\Omega_r m}{2}
\Bigg\{
\frac{e^2}{\epsilon r_0^3}
+
\frac{3\xi^2 e^2}{\epsilon r_0^5}-\mu\omega_0^2
+
\frac{6Gv}{r_0}\,
e^{-\frac{G^2\sigma^2}{2}}
\Bigg[
B_1^{c}\left(\frac{Gr_{0}}{2}\right)
-
\frac{\Delta}{1+\Delta^{2}/2}
\Big[
B_{7}^{c}\left(\frac{Gr_{0}}{2}\right)
-
B_{5}^{c}\left(\frac{Gr_{0}}{2}\right)
\Big]
\\
&+
\frac{\Delta^{2}}{4\left(1+\Delta^{2}/2\right)}
\Big[
B_{13}^{c}\left(\frac{Gr_{0}}{2}\right)
-
B_{11}^{c}\left(\frac{Gr_{0}}{2}\right)
\Big]
\Bigg]
\Bigg\},
\end{aligned}
\label{eq:dE_Omega}
\ee
where 
\be
B^{c}_{m}(z)\equiv J_{m}(z)-\frac{G^{2}\xi^{2}}{8}\left[-\frac{J_{m+1}(z)-J_{m-1}(z)}{2z}+\left(1-\frac{m^{2}}{z^{2}}\right)J_{m}(z)\right].
\ee

\end{widetext}
The $m$-independent terms are the quantum metric corrections, while the terms with prefactor $m\Omega_r/2$ constitute the Berry curvature corrections. The functions $B_{m}^{\mathrm{c}}$ account for the leading finite-width correction associated with radial fluctuations of the pair. For the rotationally symmetric center-of-mass ansatz used here, the center-of-mass Berry curvature contribution vanishes.

We now use the quantum-geometric correction in Eq.~\eqref{eq:dE_Omega} to study the critical Berry curvature for the transition from $m=0$ to $m=-1$ pairing in the presence of the moiré potential. For each set of parameters $(r_s,\lambda,1/\nu_m)$, we first minimize the unperturbed pair energy $E_0$, including the rotational kinetic energy for $m\neq 0$, independently in the $m=0$ and $m=-1$ angular momentum sectors with respect to $(\sigma, r_0, \xi, \Delta)$. The optimal parameters are then substituted into Eq.~\eqref{eq:dE_Omega} to yield the pair energy for each $m$ as $E^{(m)}_\Omega = E_0^{(m)} + \Delta E_\Omega^{(m)}$. The critical $\Omega$ for the $m=0$ to $m=-1$ transition is determined from the level crossing condition $E^{(0)}_\Omega= E^{(-1)}_\Omega$.

Like the exact diagonalization of Sec.~\ref{sec:qg-ed}, this estimate also gives a reduction of the critical $\omega$ for $\nu_m=1/3$ and $1/4$. This estimate, however, is controlled only deep in the crystalline regime, $r_s\gg1$. At experimentally relevant densities it is quantitatively unreliable. In particular, for $\nu_m=1/4$ it substantially overestimates the reduction of the critical $\omega$. The hierarchy obtained from exact diagonalization is recovered only for $r_s\gtrsim1000$.

\end{document}